\documentclass[nofootinbib,preprintnumbers,superscriptaddress,aps,pra,10pt]{revtex4-2}
\usepackage{amsmath}
\usepackage{amsthm}
\usepackage{amssymb}
\usepackage{graphicx}
\usepackage{color}
\usepackage[hidelinks]{hyperref}
\usepackage{braket}
\usepackage{dsfont}
\usepackage{array}
\usepackage{placeins}
\usepackage{physics}
\usepackage[most]{tcolorbox}
\usepackage[math]{cellspace}
\usepackage{enumitem}
\theoremstyle{definition}
\newtheorem{definition}{Definition}
\makeatletter
\g@addto@macro\bfseries{\boldmath}
\makeatother

\renewcommand{\tr}{\mathrm{tr}}
\newtheorem{theorem}{Theorem}[section]

\newcommand{\OXexpaff}{Department of Physics, Keble Road, University of Oxford, OX1 3RH, UK}
\newcommand{\PETaff}{Peterhouse, Trumpington Street, Cambridge CB2 1RD, UK}
\newcommand{\CAVaff}{Cavendish Laboratory, University of Cambridge, Cambridge CB3 0HE, UK}

\tcbset{analysisbox/.style={
  enhanced,
  breakable,
  colback=white,
  colbacktitle=white,
  colframe=black,
  coltitle=black,
  boxrule=0pt,
  toprule=0.4pt,
  bottomrule=0.4pt,
  titlerule=0pt,
  arc=0pt,
  boxsep=0pt,
  left=0pt,
  right=0pt,
  top=0.5em,
  bottom=0.5em,
  toptitle=0.5em,
  bottomtitle=0.4em,
  fonttitle=\normalfont
}}

\begin{document}
\raggedbottom
\clubpenalty=10000
\widowpenalty=10000

\title{Testing the classicality of spin at particle colliders}

\author{Ida \AA sljung}
\affiliation{\OXexpaff}

\author{Rados\l{}aw Grabarczyk}
\affiliation{\PETaff}
\affiliation{\CAVaff}

\begin{abstract}
We identify a nontrivial superset of \textit{classical} local hidden-variable theories (LHVTs) of spin correlations between decaying particles. Using Spekkens' notion of measurement noncontextuality, we argue that requiring an LHVT of well-studied spin-$J$ particles to be classical restricts every response function to be a combination of spherical harmonics of degree at most $2J$. We further show that using accessible momentum measurements without external settings, one can exclude all such classical LHVTs. First, we argue that from existing measurements of $t\bar t$ spin entanglement one may already exclude classical LHVTs of spin-1/2 particle decays. Next, we derive a new witness for excluding classical LHVTs of spin-1 particle decays using nonresonant $ZZ$ production at the LHC as well as $H\rightarrow Z Z^{*}$ decays.

\end{abstract}

\maketitle
\tableofcontents
\clearpage

\section{Introduction}
Multiple witnesses of spin entanglement for particle colliders have recently been constructed using \textit{Bell operators} whose expectation values are accessible through quantum state tomography~\cite{Caban, Barr, BarrCabanRembielinskiSpin, Aguilar_Saavedra_2023, Ashby_Pickering_2023, Fabbrichesi_2023, Aoude, theo, Squared-spin-Bi, FictitiousStates, Aguilar-Saavedra-Tripartite, ZNLO1, WithoutDecays, ZNLO3, review, anotherreview, SSBell}. In analogy to conventional low-energy \textit{Bell tests}, one might expect to also infer nonlocality from such measurements. However, one of the core assumptions of Bell's theorem~\cite{Bell}, measurement independence, is difficult to justify in such experiments because the spin measurement settings cannot be freely chosen --- particles such as the top quark or $W$ and $Z$ bosons decay before their spin can be measured directly. This limitation was pointed out in Ref.~\cite{Dreiner} and in follow-up papers~\cite{Dreiner2, Dreiner3, Low, Fabbrichesi}.

\begin{figure}[!htbp]
\centering
\includegraphics[width=0.82\textwidth]{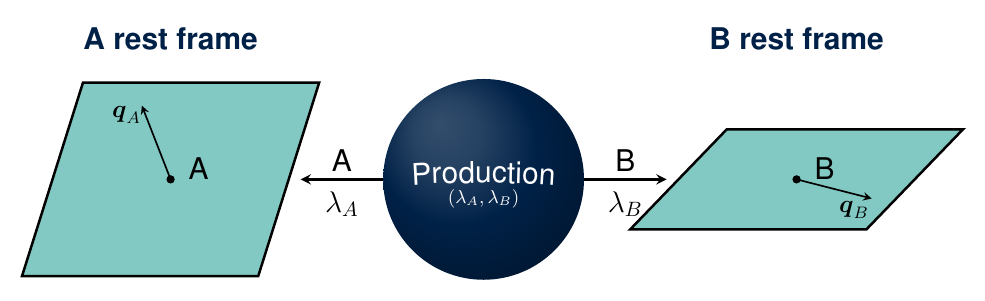}
\caption{Pictorial representation of a local hidden variable model for the decay directions of a pair of unstable particles.}
\label{LHVTCartoon}
\end{figure}

Let us illustrate the reason why a loophole-free Bell test cannot be performed in the current setup. Consider two decaying particles $A$ and $B$ and the corresponding rest-frame decay directions of their daughter particles, $\boldsymbol{q}_A$ and $\boldsymbol{q}_B$, which follow the joint probability distribution $p(\boldsymbol{q}_A, \boldsymbol{q}_B)$. The central question in quantum tests at colliders is whether this distribution can be explained by a local hidden-variable theory (LHVT) of the form
\begin{equation}
\forall_{\boldsymbol{q}_A, \boldsymbol{q}_B \in S^2} \quad p(\boldsymbol{q}_A, \boldsymbol{q}_B) = \sum\limits_{\lambda_A, \lambda_B \in \Lambda} p_A(\boldsymbol{q}_A | \lambda_A) \, p_B(\boldsymbol{q}_B | \lambda_B) \, p_H(\lambda_A, \lambda_B),
\label{eq:separability}
\end{equation}
where $p_H(\lambda_A,\lambda_B)$ is the joint probability distribution of the hidden variables, and $\Lambda$ is the unrestricted set of hidden variables for each particle. Sums over continuous hidden variables are understood as integrals. We call
the probability of a measurement outcome given a hidden variable a \emph{response function}; in Equation~\eqref{eq:separability}, these are the
decay-direction distributions $p(\boldsymbol{q}|\lambda)$, which must be real, nonnegative, and normalised.\footnote{In light of previous literature on this subject~\cite{Dreiner2}, we would like to emphasise the necessity of the response functions to be real, nonnegative, and normalised \textit{for each individual value of} $\lambda_A$ \textit{and} $\lambda_B$, not only upon averaging over the hidden variables. To highlight this point, we show in Appendix~\ref{complexresponse} that allowing response functions to be complex, as is done in Ref.~\cite{Dreiner2} implies the existence of ``LHVTs'' even for loophole-free Bell tests with $\lambda$-independent measurement settings, seemingly contradicting the results of well-established low-energy Bell tests.} $S^2$ denotes the unit sphere. A local hidden-variable model is shown pictorially in Figure~\ref{LHVTCartoon}.

If the response functions are not constrained beyond being valid probability distributions, a local decomposition of $p(\boldsymbol{q}_A, \boldsymbol{q}_B)$ always exists~\cite{Dreiner, Dreiner2, Dreiner3, TestingWithCrossSections, Low}. This model, known as Kasday's construction, was first presented in Ref.~\cite{Kasday}. In the collider physics context, the construction identifies the hidden variables with unit vectors, $\lambda_A,\lambda_B\in\Lambda=S^2$, and is given by
\begin{align}
&p_A(\boldsymbol{q}_{A} | \lambda_{A}) = \delta(\boldsymbol{q}_{A} - \lambda_{A}), \nonumber \\
&p_B(\boldsymbol{q}_{B} | \lambda_{B}) = \delta(\boldsymbol{q}_{B} - \lambda_{B}), \nonumber \\
&p_H(\lambda_A, \lambda_B) = p(\lambda_A, \lambda_B).
\label{eq:Kasday}
\end{align}
The hidden variables thus predetermine the decay directions, providing a local description of any observed joint decay distribution.

Instead, quantum tests at colliders often aim to witness entanglement. This is commonly understood as ruling out separable quantum-mechanical descriptions of the system at hand. This kind of test is equivalent to the test of existence of the decomposition in Equation~\eqref{eq:separability} with response functions constrained to those achievable by the quantum-mechanical decays of a particle in the channel of interest. The ``hidden variables'' $\lambda_A$ and $\lambda_B$ correspond to the individual spin states in a separable mixture. In quantum mechanics, no particle with finite angular momentum can produce a Dirac delta response function, so Kasday's construction is irrelevant to these tests.

Although we cannot exclude all LHVTs from decay distributions alone, it is meaningful to ask which classes of LHVTs we can exclude and whether these classes are physically motivated. Between the class we exclude in entanglement tests and unrestricted local models such as Kasday's construction lies a large space of theories. Our aim is to narrow this gap.

We first categorise the theories within this space according to whether they satisfy measurement noncontextuality, a physically motivated criterion for classicality~\cite{Spekkens2005,Spekkens2008}. The exclusion of measurement noncontextual LHVTs would thus provide a means of probing nonclassical spin correlations at particle colliders.\footnote{Recently, Ref.~\cite{Fucci2026} proposed a collider Bell-test protocol based on independently chosen analysis axes and postselection, in which a violation of a Bell inequality can witness either Bell nonlocality or measurement contextuality for particles of spin-1/2. Here, we show how to exclude all measurement noncontextual LHVTs for pairs of spin-1/2 and spin-1 particles using momentum measurements alone, without external settings.} A central quantum-mechanical prediction is that the decay angular distribution of a spin-$J$ particle contains only spherical harmonics with $l\leq 2J$. In Section~\ref{sec:noncontextual}, we prove that measurement noncontextuality imposes the same angular restriction on the response functions of LHVTs, without assuming any initial regularity of these functions.

We therefore consider the exclusion of LHVTs with response functions truncated at a finite spherical-harmonic order $L_{\max}$ in Section~\ref{sec:bandwidth}. Excluding such a class of analytic LHVTs also excludes all measurement noncontextual LHVTs for particles of spin $J=L_{\max}/2$. For $L_{\max}=1$, this can be achieved through existing observations of top-quark entanglement under the relevant decay assumptions. For $L_{\max}=2$, we show that the corresponding class is strictly larger than the class of separable spin-1 quantum models and discuss its exclusion using a correlation witness developed in Section~\ref{sec:inequality}. We investigate the potential to perform this test with the $H \rightarrow ZZ^{*} \rightarrow e^+ e^- \mu^+ \mu^-$ and $pp \rightarrow ZZ \rightarrow e^+ e^- \mu^+ \mu^-$ processes, including a study of higher-order corrections.

In Appendix~\ref{sec:analytic}, we show how to exclude, in principle, the broader class of LHVTs with analytic response functions. This is experimentally challenging, as we require $p(\boldsymbol{q},\boldsymbol{q})=0$ for all $\boldsymbol{q}$.

\begin{figure}[!htbp]
    \centering
    \includegraphics[width=0.48\textwidth,trim=0 0 0 92pt,clip]{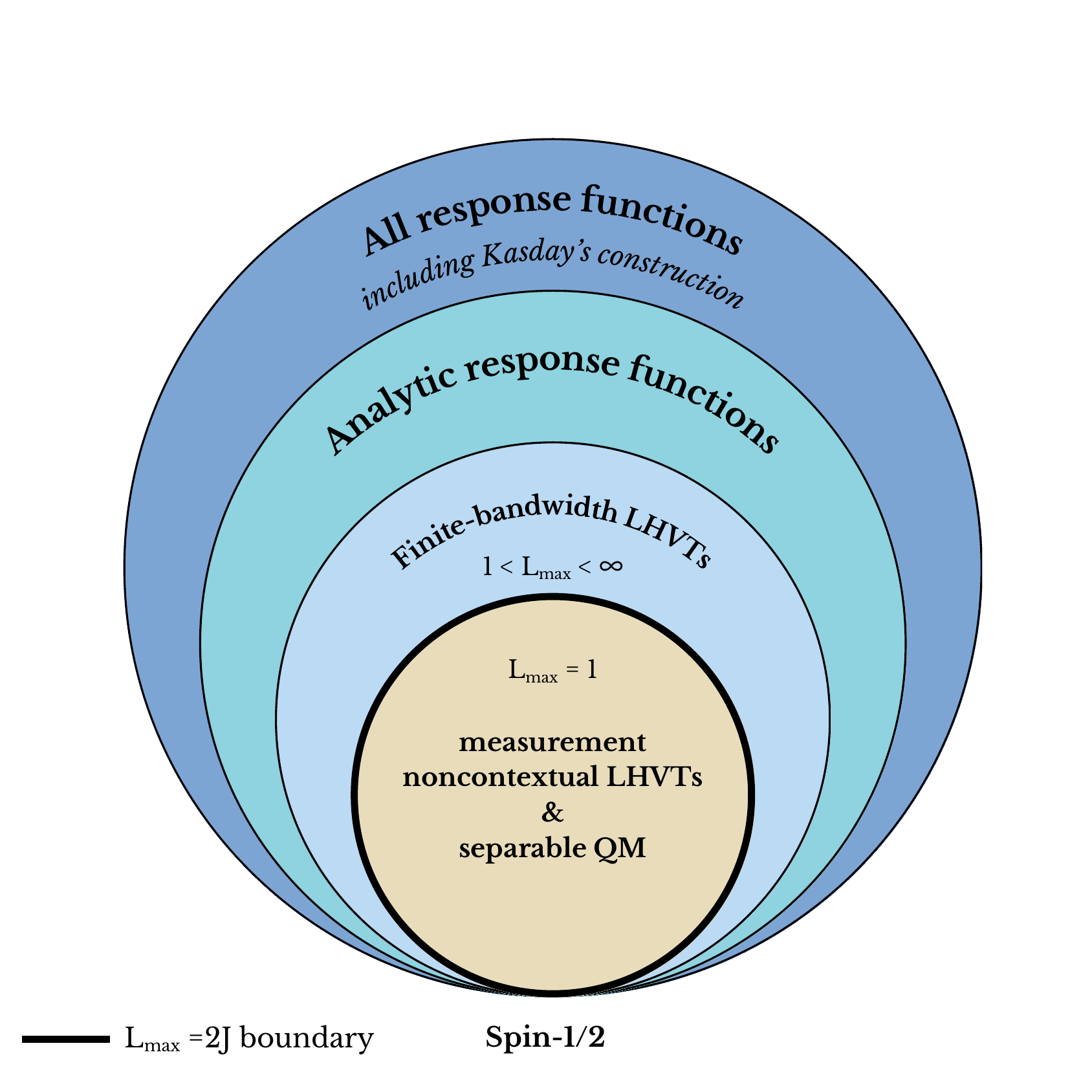}
    \hfill
    \includegraphics[width=0.48\textwidth,trim=0 0 0 92pt,clip]{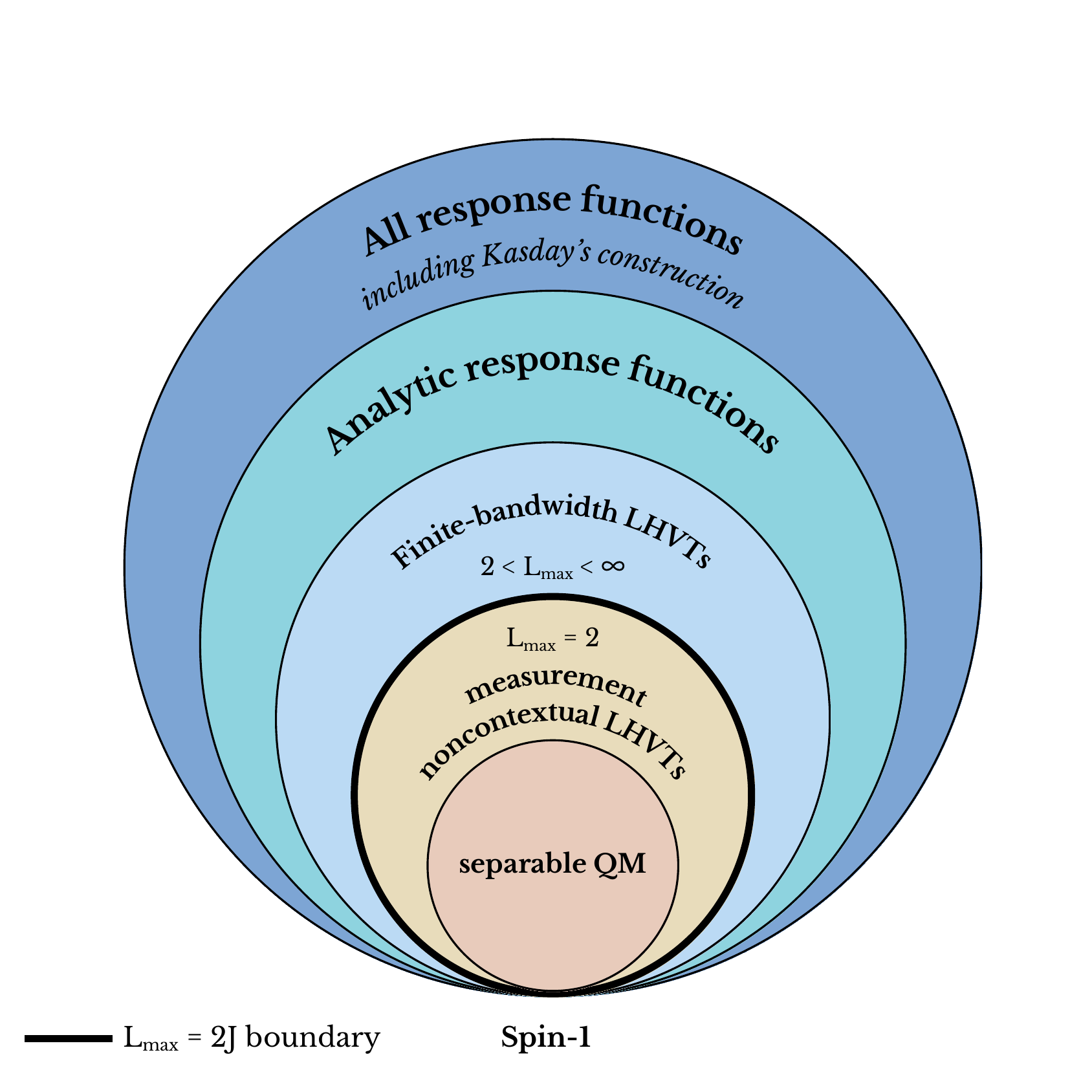}
    \caption{Hierarchy of LHVTs according to the restrictions imposed on their response functions $p(\boldsymbol{q}|\lambda)$ for spin-$1/2$ (left) and spin-1 (right) particles. $L_{\max}$ denotes the truncation order of the spherical-harmonic expansion, and the thick black line indicates the $L_{\max}=2J$ boundary. All measurement noncontextual LHVTs lie within this boundary. We do not assume the converse. For spin-$1/2$ particles with unit spin-analysing power, the $L_{\max}=1$ class coincides with separable quantum models. For spin-1 particles, the corresponding $L_{\max}=2$ class (the class which we call QDLMs) is strictly larger than the class of separable quantum models. The exclusion of these classes is discussed in Section~\ref{sec:bandwidth}.}
    \label{fig:responsefunctions}
\end{figure}

\clearpage
\section{Measurement noncontextual local hidden variable models}
\label{sec:noncontextual}

For a spin-$J$ particle, the quantum decay distribution
contains no spherical harmonics with $l>2J$. Therefore,
for every allowed preparation $P$,
\begin{equation}
\int\limits_{S^2}\dd\Omega\,
p(\boldsymbol{q}|P)Y_{lm}(\boldsymbol{q})=0,
\qquad l>2J.
\end{equation}
Here, a preparation $P$ denotes a physical procedure that prepares the system in a particular state or ensemble. The upper limit $2J$ follows from rotational covariance together with the decomposition of operators on the spin-$J$ Hilbert space into irreducible tensor operators of ranks $l=0,\ldots,2J$~\cite{Edmonds1957,Varshalovich1988}.

Consider a general hidden-variable model of production and decay of the form
\begin{equation}
    p(\boldsymbol{q} | P) = \int \dd\lambda\; p(\boldsymbol{q} | \lambda) p(\lambda | P).
\end{equation}
In a general hidden-variable model, the response function can contain any number of higher spherical harmonics as long as they average to zero. One example of such a model is Kasday's construction.

Measurement noncontextuality is a criterion for classicality which requires that the representation of a measurement outcome does not depend on its measurement context: a hidden-variable model cannot distinguish between two measurement procedures if no experiment on the system can distinguish between them \cite{Spekkens2005}. This restricts the possible choices of the response function. In what follows we show that, for a spin-$J$ particle, the response functions of any measurement noncontextual LHVT contain no spherical harmonics beyond order $2J$, establishing the $L_{\max}=2J$ boundary in
Figure~\ref{fig:responsefunctions}.

\subsection{Post-processing and operational equivalence}

We will denote an event being accepted as a ``YES'' outcome. Consider a procedure $Q_r$ which for each observed decay direction $\boldsymbol{q}$, assigns the classical outcome YES with probability $r(\boldsymbol{q})$, where $0\leq r(\boldsymbol{q})\leq1$.
\begin{equation}
\Pr(\mathrm{YES}|Q_r,P)=\int\limits_{S^2}\dd\Omega\; r(\boldsymbol{q})\,p(\boldsymbol{q}|P).
\label{eq:effect}
\end{equation}

\begin{definition}[Operational equivalence]
Two post-processings $Q_r$ and $Q_{r'}$ are \emph{operationally equivalent}, $Q_r\simeq Q_{r'}$, if $\Pr(\mathrm{YES}|Q_r,P)=\Pr(\mathrm{YES}|Q_{r'},P)$ for every preparation $P$.
\label{def:operationalequivalence}
\end{definition}
It is especially important to note ``for every preparation $P$'' in the above definition. For instance, the absence of higher-order spherical harmonics in an inclusive sample could simply be due to cancellations between different preparations. In principle, it suffices to establish operational equivalence using a \textit{tomographically complete} set of preparations, i.e.\ a set whose measurement statistics determine those of all other allowed preparations~\cite{Fucci2026}. In this paper, we assume that the particles in question are sufficiently well studied to justify the absence of spherical harmonics with $l>2J$ for every allowed preparation, after accounting for backgrounds, acceptance effects and higher-order radiative contributions.

Since the post-processing is a classical operation on the recorded outcome, an ontological model represents it classically: the probability that $Q_r$ outputs YES given the hidden variable $\lambda$ is given by
\begin{equation}
p(\mathrm{YES}\,|\,Q_r,\lambda)=\int\limits_{S^2}\dd\Omega\;r(\boldsymbol{q})\,p(\boldsymbol{q}|\lambda).
\label{eq:postproc}
\end{equation}

\begin{definition}[Measurement noncontextuality]
An ontological model is \emph{measurement noncontextual} if
operationally equivalent measurement events have
identical ontological response functions. That is,
\begin{equation}
Q_r\simeq Q_{r'}\quad\Longrightarrow\quad p(\mathrm{YES}\,|\,Q_r,\lambda)=p(\mathrm{YES}\,|\,Q_{r'},\lambda)\quad\forall\lambda\in\Lambda .
\end{equation}
An LHVT is measurement noncontextual if this holds for the responses of each particle~\cite{Spekkens2005}.
\label{def:measurementnoncontext}
\end{definition}

\newpage
\subsection{Measurement noncontextuality forces bandwidth \texorpdfstring{$2J$}{2J}}

\begin{theorem}
Assume that no allowed preparation of a spin-$J$ particle yields a decay distribution with harmonics beyond order $2J$.
Then every response function of a measurement noncontextual local hidden-variable theory describing its decay has a spherical-harmonic expansion of the form
\[
p(\boldsymbol{q} | \lambda)
=
\sum_{l=0}^{2J}
\sum_{m=-l}^{l}
c_{lm}(\lambda)\,Y_{lm}(\boldsymbol{q}).
\]
\end{theorem}

\begin{proof}
Consider two post-processing procedures $Q_+$ and $Q_-$
with probabilities
\begin{equation}
r_\pm(\boldsymbol{q})
=
\frac12\pm\epsilon Y_{lm}(\boldsymbol{q}),
\qquad l>2J,
\end{equation}
where $Y_{lm}$ are real spherical harmonics and
$\epsilon>0$ is chosen such that $0\leq r_\pm\leq1$.

Using Equation~\eqref{eq:effect}, we obtain
\begin{equation}
\Pr(\mathrm{YES}|Q_\pm,P)
=
\frac12
\pm\epsilon
\int\limits_{S^2}\dd\Omega\,
p(\boldsymbol{q}|P)Y_{lm}(\boldsymbol{q})
=
\frac12.
\end{equation}
Thus, $Q_+\simeq Q_-$, and measurement noncontextuality as defined in Definition~\ref{def:measurementnoncontext} requires
\begin{equation}
p(\mathrm{YES}|Q_+,\lambda)
=
p(\mathrm{YES}|Q_-,\lambda).
\end{equation}
Substituting in the response function given by Equation~\eqref{eq:postproc}, we find
\begin{equation}
\int\limits_{S^2}\dd\Omega\,
p(\boldsymbol{q}|\lambda)Y_{lm}(\boldsymbol{q})=0,
\qquad l>2J.
\label{eq:vanishing_moments}
\end{equation}
Hence, all spherical-harmonic moments of the response
function with $l>2J$ vanish.

The full set of spherical-harmonic moments determines the response $p(\boldsymbol q|\lambda)$ uniquely, even when it is singular, as in Kasday's construction. This is because any distribution on $S^2$ is fixed by its averages of smooth functions, and every smooth function on $S^2$ is a limit of finite sums of spherical harmonics.\footnote{%
More precisely, the response is a finite Borel measure $\mu_\lambda$ on
$S^2$, which includes Dirac delta distributions. By the Stone--Weierstrass
theorem, finite sums of spherical harmonics are uniformly dense in the
continuous functions on $S^2$. Two finite measures with equal
spherical-harmonic moments therefore agree on every continuous function. By the uniqueness part of the Riesz--Markov representation theorem the two measures coincide.} Denote the moments with $l \le 2J$ by $c_{lm}(\lambda) = \int_{S^2}\dd\Omega\,
Y_{lm}(\boldsymbol q)\, p(\boldsymbol q|\lambda)$. By orthonormality, the
finite sum $\sum_{l\le 2J}\sum_m c_{lm}(\lambda) Y_{lm}(\boldsymbol q)$ has
the same moments as $p(\boldsymbol q|\lambda)$ for $l \le 2J$, while both have vanishing moments for $l > 2J$. Since the moments uniquely determine the response, the two coincide:
\begin{equation}
p(\boldsymbol{q}|\lambda)
=
\sum_{l=0}^{2J}
\sum_{m=-l}^{l}
c_{lm}(\lambda)Y_{lm}(\boldsymbol{q}).
\end{equation}
Thus, measurement noncontextuality restricts the
response function to $L_{\max}\leq2J$, without
assuming analyticity or any initial regularity of
the response.
\end{proof}

We have thus established the $L_{\max}=2J$ boundary shown in Figure~\ref{fig:responsefunctions}: any
measurement noncontextual LHVT describing a decaying spin-$J$ particle must lie within this finite-bandwidth class.

\clearpage

\section{Excluding measurement noncontextual LHVTs at colliders}
\label{sec:excludinglhvt}
\label{sec:bandwidth}

Under the assumption of Section~\ref{sec:noncontextual}, excluding the family with $L_{\max}\leq 2J$ also excludes all measurement noncontextual LHVTs for spin-$J$ particles, as illustrated in Figure~\ref{fig:responsefunctions}. In Appendix~\ref{app:shadow}, we investigate the structure of the measurement contextual LHVTs that remain beyond this boundary.

\subsection{\texorpdfstring{$L_{\max}=1$}{Lmax = 1}\texorpdfstring{\quad}{ }Top-quark entanglement}
\label{sec:top}

For $L_{\max}=1$, the most general response function is
\begin{equation}
\label{eq:truncation1}
p(\boldsymbol{q} | \lambda) = \frac{1 + \boldsymbol{q}^T\boldsymbol{a}(\lambda)}{4\pi},
\end{equation}
where nonnegativity requires $|\boldsymbol{a}(\lambda)|\leq 1$ for all $\lambda$.
In quantum mechanics, $\boldsymbol{a}(\lambda)$ is the Bloch vector of a spin-$1/2$ particle scaled by the spin-analysing power $\kappa$, so $|\boldsymbol{a}(\lambda)|\leq|\kappa|$.
For $|\kappa|=1$, all $L_{\max}=1$ local models can therefore be generated by separable states of two spin-$1/2$ particles.
As noted in Ref.~\cite{TestingWithCrossSections}, we can use entanglement measurements to rule out this family of ``classical correlations''.

Let $\boldsymbol{q}_A$ and $\boldsymbol{q}_B$ be the charged-lepton directions in dileptonic $t\bar t$ decays. Assuming full angular acceptance, Equations~\eqref{eq:separability} and~\eqref{eq:truncation1} give
\begin{equation}
\label{eq:topD}
D \equiv -3\langle \boldsymbol{q}_A^T \boldsymbol{q}_B\rangle_{\boldsymbol{q}_A,\boldsymbol{q}_B}
= -\frac{1}{3}\sum\limits_{\lambda_A, \lambda_B \in \Lambda} p_H(\lambda_A, \lambda_B)\,
\boldsymbol{a}_A^T(\lambda_A)\boldsymbol{a}_B(\lambda_B)
\geq -\frac{1}{3}.
\end{equation}
To conclude this, we require no assumption on the spin-analysing power; the only assumption is that top quark decay distributions have no spherical harmonics of order 2 or higher. This can be directly verified experimentally.  

From the measurements of $D$ in the dilepton channel~\cite{ATLASttbar,CMSttbar}, we can thus rule out the entire $L_{\max}=1$ family.

\subsection{\texorpdfstring{$L_{\max}=2$}{Lmax = 2}\texorpdfstring{\quad}{ }Quadratic Decay Local Models}
\label{sec:quadratic}

We call LHVTs with $L_{\max}=2$ Quadratic Decay Local Models (QDLMs). Their response functions take the form
\begin{equation}
\label{eq:truncation2}
p(\boldsymbol{q} | \lambda) = \frac{1}{4\pi}\left(\boldsymbol{q}^T\boldsymbol{b}(\lambda) + 3 \,\boldsymbol{q}^T B(\lambda) \boldsymbol{q}\right),
\end{equation}
where $B(\lambda)$ is a real symmetric $3\times 3$ matrix and normalisation requires $\tr(B(\lambda))=1$.
Since the linear term cancels in $p(\boldsymbol q|\lambda)+p(-\boldsymbol q|\lambda)$, nonnegativity requires $B(\lambda)$ to be positive semidefinite (PSD) for all $\lambda$.

Consider a spin-1 gauge boson with density matrix $\rho$ decaying into a fermion--antifermion pair. At leading order and neglecting the fermion masses, we get
\begin{equation}
B_{ij}(\lambda) = \frac{1}{4}\Tr\left(\rho\,\{\hat{S}_i,\hat{S}_j\}\right),
\end{equation}
where $\hat S_i$ are the spin-1 matrices and $\{\vdot,\vdot\}$ denotes the anticommutator.
For any unit vector $\boldsymbol{c}$,
\begin{equation}
\boldsymbol{c}^{\,T} B(\lambda) \boldsymbol{c} = \frac{1}{2}\Tr\left(\rho\left(\boldsymbol{c} \cdot \hat{\vec{S}}\right)^2\right) \leq \frac{1}{2},
\label{eq:eigenvalue-constraint}
\end{equation}
so the largest possible eigenvalue of $B(\lambda)$ is $1/2$.

For QDLMs, this eigenvalue can reach $1$. For example, the response function
\begin{equation}
p(\boldsymbol{q}|\lambda) = \frac{3}{4\pi} \boldsymbol{q}^T \begin{pmatrix}
  0 & 0 & 0\\
   0 & 0 & 0 \\
 0 & 0 & 1 \end{pmatrix} \boldsymbol{q} = \frac{3}{4\pi} \cos^2(\theta)
\end{equation}
belongs to the $L_{\max}=2$ family and cannot be generated by any spin state of the decaying gauge boson.

As we show in Appendix~\ref{app:SSBell}, QDLMs can violate the SS-Bell inequality~\cite{SSBell} used to detect entanglement between spin-1 particles. We therefore need a new test to reject them.

\clearpage
\section{Rejecting QDLMs}
\label{sec:inequality}
\begingroup
\setlength{\abovedisplayskip}{5pt}
\setlength{\belowdisplayskip}{5pt}
\setlength{\abovedisplayshortskip}{2pt}
\setlength{\belowdisplayshortskip}{3pt}
To reject QDLMs, we use the fact that $B(\lambda)$ in Equation~\eqref{eq:truncation2} is PSD for all $\lambda$. Defining $Q_{ij} = (5q_i q_j - \delta_{ij})/2$, we have $\int_{S^2}\dd\Omega\, Q_{ij}\,p(\boldsymbol{q}|\lambda) = B_{ij}(\lambda)$.

For the two decays, we denote the matrices in Equation~\eqref{eq:truncation2} by $A(\lambda_A)$ and $B(\lambda_B)$. From Equation~\eqref{eq:separability}, we obtain
\begin{equation}
\label{eq:corrtensor}
\tilde{C} \equiv \langle Q^A \otimes Q^B\rangle_{\boldsymbol{q}_A,\boldsymbol{q}_B}
= \sum\limits_{\lambda_A, \lambda_B \in \Lambda} p_H(\lambda_A, \lambda_B)\, A(\lambda_A) \otimes B(\lambda_B).
\end{equation}
Since both $A(\lambda_A)$ and $B(\lambda_B)$ are PSD, so is $\tilde{C}$.

In quantum mechanics, at leading order and neglecting the fermion masses, we get
\begin{equation}
\label{eq:CtdefQM}
\tilde{C}_{3(i - 1) + k, 3(j - 1) + l} = C_{ijkl} = \frac1{16}\Tr\left(\rho\left[\{\hat{S}_i, \hat{S}_j\} \otimes \{\hat{S}_k, \hat{S}_l\}\right]\right).
\end{equation}
For some spin states $\rho$, we find negative eigenvalues of $\tilde{C}$. We therefore propose to measure its smallest eigenvalue,
\begin{equation}
\label{eq:tomography}
\mathcal{B} = \min\limits_{\boldsymbol{k} \in \mathbb{R}^9 \setminus \{\boldsymbol{0}\}} \frac{\boldsymbol{k}^T \tilde{C} \boldsymbol{k}}{\boldsymbol{k}^T \boldsymbol{k}}.
\end{equation}
\par\noindent\begin{minipage}{\linewidth}
In Appendix~\ref{app:proof}, we prove the following theorem:
\begin{theorem}[Inequality]
\label{thm:bell}
Let $p(\boldsymbol{q}_A,\boldsymbol{q}_B)$ be any probability distribution on $S^2\times S^2$.
\begin{enumerate}[label=(\roman*)]
  \item If $p$ admits a QDLM, then $\mathcal{B}\ge 0$.
  \item Bipartite spin-1 systems can produce a minimum of $\min\limits_{\text{QM}}\mathcal{B} = -\tfrac{1}{16}$.
\end{enumerate}
\end{theorem}
\end{minipage}\par
\noindent The quantum lower bound of $-1/16$ is achieved by pure states of the form
\begin{equation}
\label{eq:maxviolation}
\ket{\psi_{\min}} = \frac1{\sqrt{2}}\left(\ket{u_1 v_1} - \ket{u_2 v_2}\right),
\end{equation}
where $\ket{n}=n_x\ket{x}+n_y\ket{y}+n_z\ket{z}$
denotes a real Cartesian polarisation state in the basis
$(\hat S_i)_{jk}=-\mathrm{i}\varepsilon_{ijk}$, equivalently
the state with spin projection zero along the real unit
vector $\boldsymbol n$. The directions satisfy
$\boldsymbol u_1\cdot\boldsymbol u_2
=\boldsymbol v_1\cdot\boldsymbol v_2=0$.

\subsection{LO-optimised \texorpdfstring{$\mathcal{B}$}{B} observable}
\label{sec:optimisation}

In practice, the $\mathcal{B}$ observable can be optimised based on the kinematic parameters of the scattering. Let us outline how we do this for truth-level analyses as an algorithm.
\newsavebox{\algorithmfootnotemark}
\sbox{\algorithmfootnotemark}{\small\footnotemark}
\footnotetext[\value{footnote}]{With fiducial cuts, we could instead adapt the method of Ref.~\cite{continuoustomography} to fit $\tilde{C}$ as a continuous function of $\Phi$ and then determine the optimal $K$ for each event.}
\begin{tcolorbox}[analysisbox,left=6pt,right=6pt,top=5pt,bottom=5pt,fontupper=\small]
For each event, we do the following
\begin{enumerate}[topsep=3pt,itemsep=2pt,parsep=0pt]
\item Reconstruct all relevant kinematic parameters necessary to fully specify the leading-order amplitude for the production process of the diboson system, denoted by $\Phi$. For example, in the $pp \rightarrow Z Z \rightarrow e^+ e^- \mu^+ \mu^-$ process, $\Phi = \{\cos(\theta), m_{ZZ}\}$, where $\theta$ is the scattering angle in the centre-of-mass frame of the $ZZ$ pair.
\item Using the values obtained for the observables in $\Phi$, find the leading-order helicity amplitudes and construct the leading-order bipartite density matrix $\rho$ in the helicity basis.
\item Using $\rho$ and Equation~\eqref{eq:CtdefQM}, construct the $\tilde{C}$ matrix and find its normalised eigenvector corresponding to the smallest eigenvalue, $\boldsymbol{k}$. Reshape it to a $3\times 3$ matrix $K$ defined by $K_{ij} = k_{3(i - 1) + j}$.
\item Reconstruct the rest-frame decay directions $\boldsymbol{q}_A$ and $\boldsymbol{q}_B$ in the helicity basis and calculate the tensors $Q^{A}_{ij}$ and $Q^{B}_{kl}$.
\item Calculate and store
\begin{equation}
\mathcal{B}_{ev} = \text{tr}
\left(K^T Q^A K Q^B\right).
\end{equation}
\end{enumerate}
The final result, which we refer to as the LO-optimised $\mathcal{B}$ observable, is the average of $\mathcal{B}_{ev}$ over all events. Since we determine $K$ from the production kinematics $\Phi$ alone, we can first average $\mathcal{B}_{ev}$ over the decay directions at fixed $\Phi$, obtaining a nonnegative value for any QDLM by Theorem~\ref{thm:bell}\,(i), and only then average over $\Phi$. This algorithm is meant to be applied to samples without fiducial cuts on final-state particles. Applying it in the presence of fiducial cuts requires an extrapolation to full phase space, which is beyond the scope of this work.\usebox{\algorithmfootnotemark}
\end{tcolorbox}
\endgroup
In this algorithm, the eigenvectors are not conditioned on higher-order contributions to the event. These can include the presence of a hard additional jet, which may significantly alter the helicity amplitudes, resulting in a suboptimal extracted $\mathcal{B}$. In measurements of this observable, this procedure can be expanded to include such cases.

\subsection{Higgs-boson decays to \texorpdfstring{$Z Z^*$}{ZZ*}}
\label{subsec:higgs-qdlm}
The quantum spin state of two vector bosons emerging from a Higgs-boson decay lies in the generalised family
\begin{equation}
\label{eq:higgs-state}
\ket{\psi(\beta)} = \frac{1}{\sqrt{2 + \beta^2}} \left(\ket{+-} - \beta \ket{00} + \ket{-+}\right), \quad \beta \in \mathbb{R}.
\end{equation}
Strictly, Higgs-boson decays into massive vector bosons restrict this family to $\beta \geq 1$. The decay into photons $H \rightarrow \gamma \gamma$ gives $\beta = 0$ instead. By calculating $\tilde{C}$ for a general $\beta$, we found that $\mathcal{B} \geq 0$ holds only for states satisfying $1/\sqrt{2}\leq |\beta| \leq 2$. An explicit expression for $\tilde{C}$ is shown in Appendix~\ref{app:Higgs}.

The massive vector-boson case has been extensively studied from the perspective of quantum tests at the LHC in Refs.~\cite{Ashby_Pickering_2023, Caban, Fabbrichesi_2023, Aguilar_Saavedra_2023}. Vector bosons with masses $m_{1}$ and $m_{2}$ are produced in state~\eqref{eq:higgs-state} with
\begin{equation}
  \label{eq:higgs-beta}
  \beta = 1 + \frac{m_H^2 - (m_{1} + m_{2})^2}{2 m_{1} m_{2}}
\end{equation}
where $m_H$ is the mass of the Higgs boson. An ensemble of Higgs-boson decays in this channel, such as a dataset collected at the LHC, is described by a mixed state comprising states with different values of $\beta \geq 1$. For the $H \rightarrow Z Z$ decay, the average is $\beta_{\rm avg} \approx 2.24$. This means that there exist Higgs-boson decays with $\beta > 2$, which can be used to reject QDLMs. To construct the relevant observable, we use the eigenvector corresponding to the eigenvalue of $\tilde{C}$ that becomes negative when $\beta > 2$. It is defined only up to a rotation about the direction of motion of either $Z$ boson, which in our case is the $z$ axis, by an angle $\alpha$. In matrix form, it reads
\begin{equation}
K_{\alpha} = \begin{pmatrix}
  0 & 0 & \sin(\alpha)\\
  0 & 0 & \cos(\alpha) \\
  -\sin(\alpha) & -\cos(\alpha) & 0 \end{pmatrix}.
\end{equation}
It is independent of $\beta$, which means that no per-event optimisation of $\mathcal{B}$ is necessary. Choosing $\alpha = 0$ and contracting with $\tilde{C}$ yields the quantum-mechanical prediction
\begin{equation}
\mathcal{B} = \frac{\boldsymbol{k}^T \tilde{C} \boldsymbol{k}}{\boldsymbol{k}^T \boldsymbol{k}} = \frac{K_{ik} K_{jl}  C_{ijkl} }{\tr(K^T K)}= \frac{C_{yyzz} + C_{zzyy}}{2} - C_{zyzy} = \frac{2-\beta}{8(2 + \beta^2)},
\label{ineq:HiggsQuantum}
\end{equation}
while all QDLMs satisfy the inequality
\begin{equation}
\mathcal{B} = \frac{C_{yyzz} + C_{zzyy}}{2} - C_{zyzy} \geq 0.
\label{ineq:BellLikeHiggs}
\end{equation}
Using Equation~\eqref{eq:corrtensor} and simplifying, we get that all QDLMs satisfy
\begin{equation}
\mathcal{B} = \frac{5}{8} \bigg\langle (q_A^x)^2 + (q_B^x)^2 + 5 (q_A^y q_B^z - q_A^z q_B^y)^2 \bigg\rangle_{\boldsymbol{q}_A,\boldsymbol{q}_B} - 1 \geq 0.
\label{ineq:q-ineq-HZZ}
\end{equation}
The violation of this inequality by $H\rightarrow ZZ^*$ is small relative to the quantum bound. The minimum value reached by the RHS of Equation~\eqref{ineq:HiggsQuantum} is achieved at $\beta_{\min} = 2 + \sqrt{6}$ and is equal to $(2 - \sqrt{6})/32 \approx -0.0140$. This should be contrasted with the absolute quantum lower bound found in Theorem~\ref{thm:bell}\,(ii), $-1/16 = -0.0625$.

Since many Higgs-boson decays lie in the $1\leq \beta \leq 2$ range where no violation occurs, a cut on $\beta$ is needed to reject QDLMs with Higgs-boson decays. This seriously compromises the feasibility of such a measurement at the LHC, even after high-luminosity runs, due to low statistics. A cut on $\beta$ also impacts perturbative convergence. A radiated photon can significantly alter the lepton-pair invariant mass entering the definition of $\beta$ given by Equation~\eqref{eq:higgs-beta}. Therefore, the perturbative convergence of $\mathcal{B}$ after a cut on $\beta$ strongly depends on the lepton-dressing radius.

\begin{figure}[!htbp]
\centering
\includegraphics[width=0.91\textwidth]{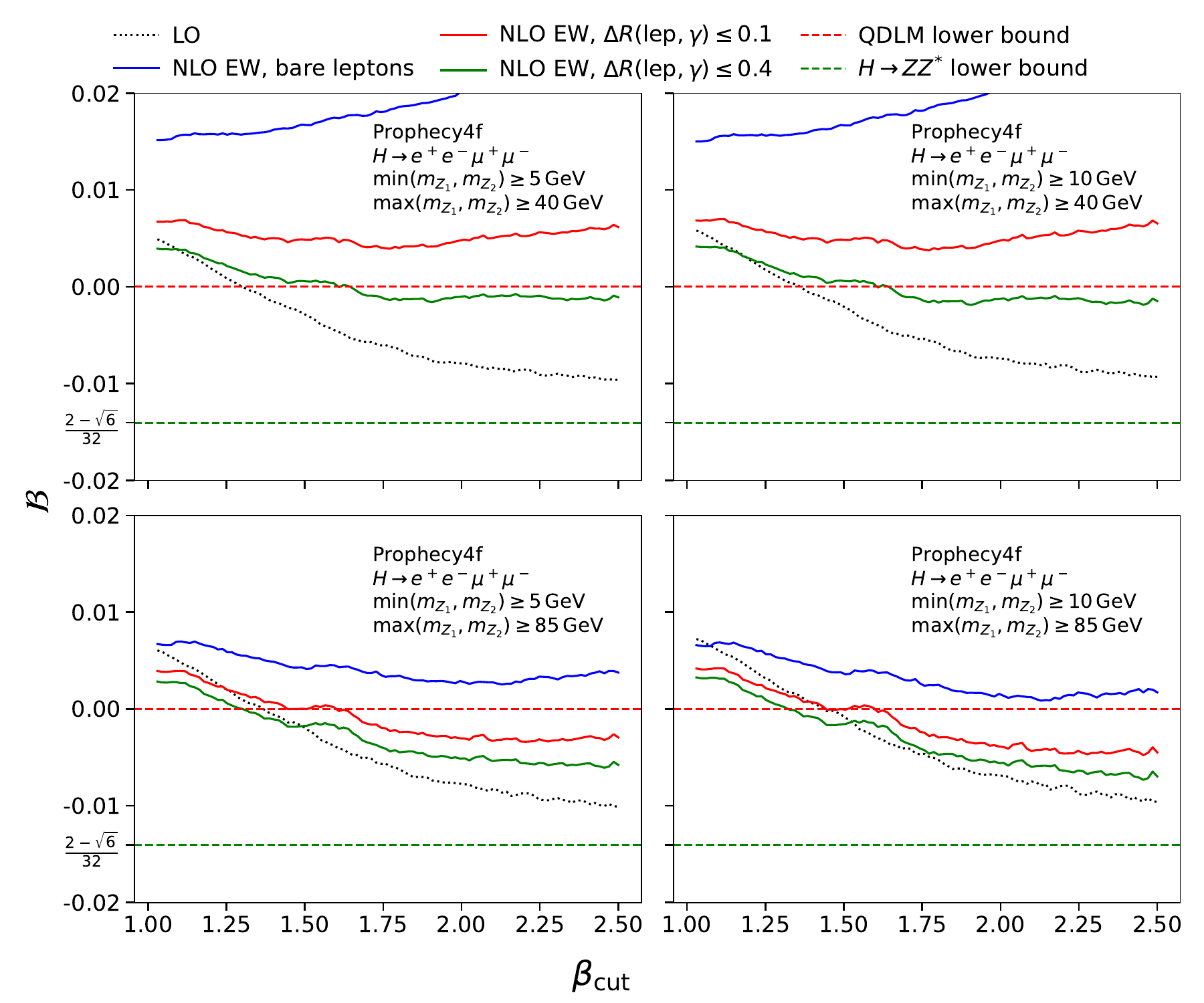}
\caption{Dependence of the $\mathcal{B}$ observable on the lower cut on $\beta$ as defined in Equation~\eqref{eq:higgs-beta}. These results were obtained using $10^6$ unweighted events generated with $\texttt{Prophecy4f}$. We observe a strong dependence of the size of NLO EW corrections on the lepton-dressing radius and cuts made on the mass of reconstructed $Z$ bosons.}
\label{fig:HiggsNLO}
\end{figure}

To study this effect, we simulate $10^6$ $H \rightarrow e^{+} e^{-} \mu^+ \mu^-$ events with the $\texttt{Prophecy4f}$~\cite{Prophecy4f} Monte Carlo generator at NLO EW accuracy. To avoid a QED collinear divergence, leptons must be recombined with radiated photons; this procedure is called lepton dressing. The nearest lepton satisfying $\Delta R(\ell,\gamma) < R_{\mathrm{dress}}$ is recombined with the photon. The results are presented in Figure~\ref{fig:HiggsNLO}. They indicate the following cuts on $Z$-boson masses reconstructed with dressed leptons: $\min\left(m_{Z1}, m_{Z2}\right) \geq 10$ GeV, $\max\left(m_{Z1}, m_{Z2}\right) \geq 85$ GeV, $\Delta R(\text{lep}, \gamma) \leq 0.4$ and $\beta \geq \beta_{\text{cut}}$ with $\beta_{\text{cut}} \in (1.75,2.00)$. Further optimisation of these cuts is left for future work. We point out that the necessary cuts are strong, and expect a test of QDLMs with Higgs-boson decays to become realistic only at future colliders.

\FloatBarrier

\subsection{Pairs of \texorpdfstring{$Z$}{Z} bosons produced above threshold}
\label{sec:continuum}

The $pp \rightarrow Z Z$ process has previously been studied in Refs.~\cite{SSBell, Fabbrichesi, Aoude} in quantum tests using observables based on Bell inequalities and entanglement markers. In this case, helicity amplitudes have a considerably more complicated structure than in Higgs decays. Moreover, the underlying quantum state is not pure due to uncertainty in the initiating quark/gluon helicity.
Note that, since $\tilde{C}$ is by definition unchanged under a parity transformation of either particle, it is independent of the initial polarisation of the beam. Thus, the results presented here in the quark channel also hold for the $e^+ e^- \rightarrow Z Z$ and $\mu^+ \mu^- \rightarrow Z Z$ processes.

\begin{figure}[!htbp]
\centering
\includegraphics[width=0.49\textwidth]{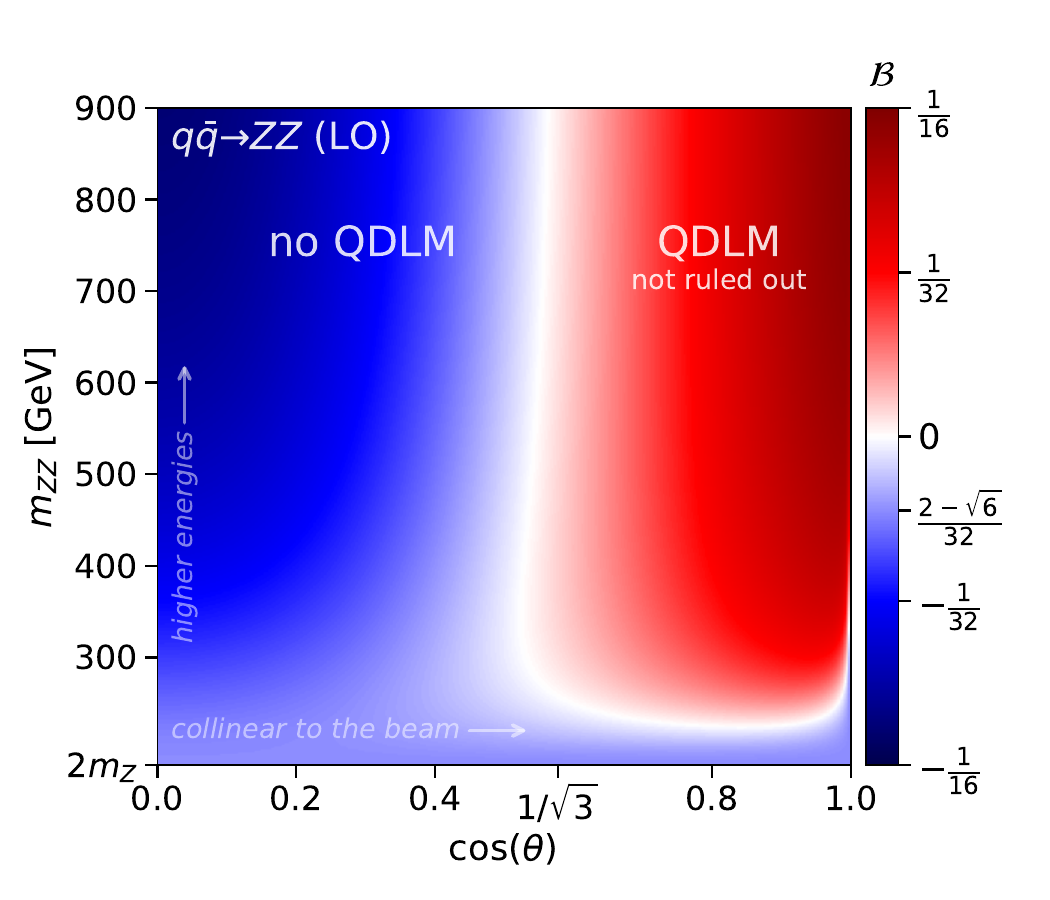}\hfill
\includegraphics[width=0.49\textwidth]{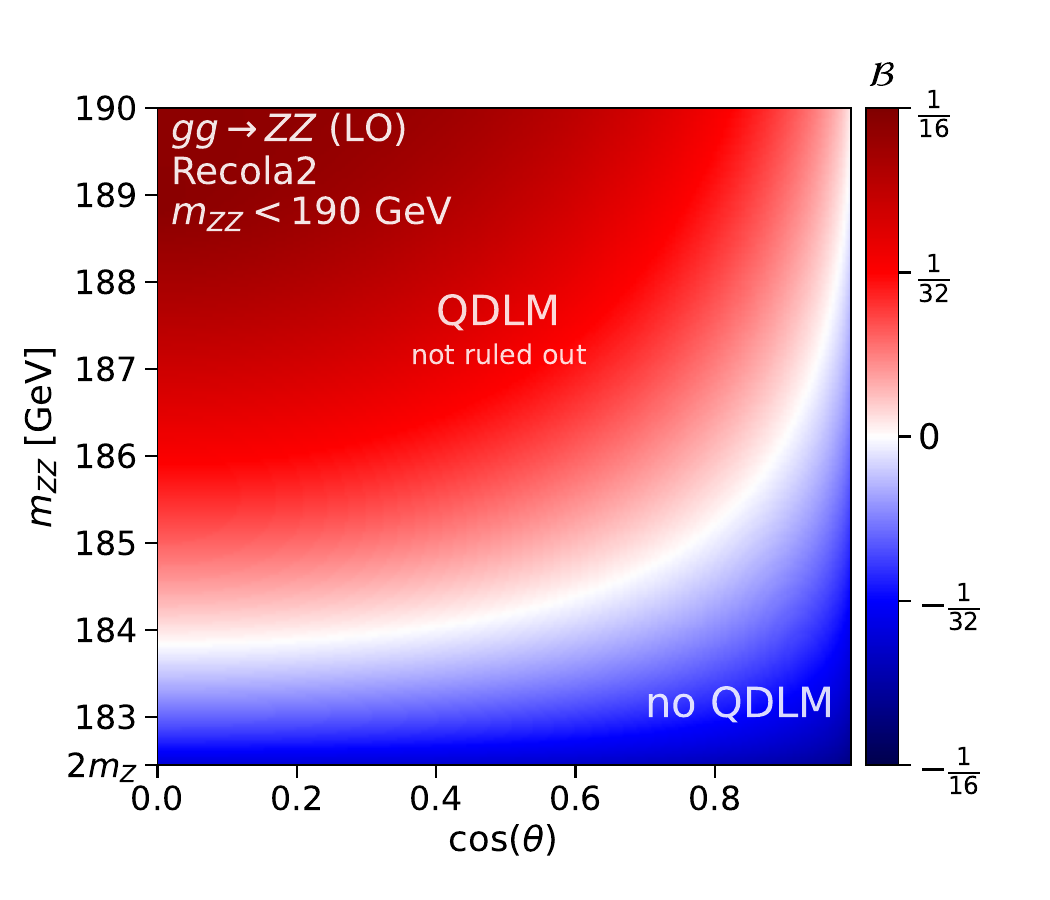}
\caption{The value of $\mathcal{B}$ calculated at lowest order for two partonic channels of nonresonant $ZZ$ production at the LHC, as a function of the diboson invariant mass, $m_{ZZ}$, and the scattering angle, $\cos(\theta)$. The left panel shows the $q\bar{q} \rightarrow ZZ$ process at leading order, and the right panel shows the $gg \rightarrow ZZ$ process at leading order (with one loop). Note the difference in $m_{ZZ}$ ranges considered, meant to highlight the interesting structures relevant to the existence of QDLMs. The $\mathcal{B} = 0$ contour and the distribution of $\mathcal{B}$ are symmetric under $\cos(\theta) \rightarrow -\cos(\theta)$.}
\label{fig:ZZLO}
\end{figure}

We begin by studying the leading-order helicity amplitudes in the quark and gluon channels. In the $\cos(\theta)$--$m_{ZZ}$ plane, we generate a uniform grid of $200\times200$ points. For each point, we calculate the helicity amplitudes of the $q\bar{q}$ and $gg$ channels. The $q\bar{q}$ channel amplitudes are computed directly from analytic expressions, and the one-loop $gg$ channel amplitudes are obtained for each point using $\texttt{Recola2}$~\cite{recola, collier}. For each point, we compute the smallest eigenvalue of $\tilde{C}$ to test for the existence of a QDLM. The results are shown in Figure~\ref{fig:ZZLO}.

In the quark channel, consider the limit in which the $Z$-boson pair is produced at threshold, $m_{ZZ} = 2m_Z$. The quantum state, shown here for the particular case when $\bar{q}$ is left-handed, is then independent of $\theta$ and equal to
\begin{equation}
\ket{\psi_{ZZ}} = \frac{1}{\sqrt{2}} (\ket{0+}_{\boldsymbol{b}} + \ket{+0}_{\boldsymbol{b}}),
\end{equation}
where $\boldsymbol{b}$ is the direction of motion of $\bar{q}$, which is chosen as the quantisation axis. Despite being locally unitarily equivalent to the maximally violating family of states, this state cannot be written in the form given by Equation~\eqref{eq:maxviolation}, so it is not maximally violating. The smallest eigenvalue of $\tilde{C}$ for this state is, remarkably, $\mathcal{B} = (2 - \sqrt{6})/32 \approx -0.0140$ --- the same value as the minimum achieved by Higgs-boson decays into massive vector bosons. We could not find a sense in which these two states are related.

In the high-energy limit, $m_{ZZ} \gg 2m_Z$, the state, now in the standard helicity basis, is
\begin{equation}
\ket{\psi_{ZZ}} = \frac{(1 - \cos(\theta))\ket{-\,-} - (1 + \cos(\theta))\ket{++}}{\sqrt{2(1 + \cos^2(\theta))}}.
\end{equation}
The smallest eigenvalue of $\tilde{C}$ in this limit is
\begin{equation}
\mathcal{B} = \frac{3\cos^2(\theta) - 1}{16(1 + \cos^2(\theta))}.
\end{equation}
It is negative when $|\cos(\theta)| < 1/\sqrt{3}$, so QDLMs can be ruled out with events in this range. The state at $\cos(\theta) = 0$, for which the outgoing $Z$-boson momentum is perpendicular to the incoming quark momentum in the centre-of-mass frame, maximally violates the inequality, reaching $-1/16$.

To study higher-order corrections, we simulate the $pp \rightarrow e^+ e^- \mu^+ \mu^-$ process at NLO+PS accuracy using $\texttt{POWHEG+PYTHIA8}$~\cite{POWHEG,NewestPythia} and compare to a leading-order simulation obtained using $\texttt{MadGraph}$~\cite{MadGraph}. At this accuracy, the gluon channel is not present; the goal of this study is to probe the effect of initial-state radiation on the extraction of $\mathcal{B}$. No fiducial cuts are applied to the leptons to allow easy extraction of the $\tilde{C}$ matrix for this study. We follow the algorithm for extracting the (LO-accurate) optimal value of $\mathcal{B}$ outlined in Section~\ref{sec:optimisation}, with a simplification: instead of calculating the helicity amplitudes for each event, we precompute the optimal eigenvectors on a $100\times100$ grid in $\cos(\theta)$--$m_{ZZ}$ and find the nearest point on this grid for the reconstructed kinematic parameters. This is significantly more efficient than calculating the $\tilde{C}$ matrix eigenvalue for each individual event.

\begin{figure}[!htbp]
\centering
\includegraphics[width=0.99\textwidth]{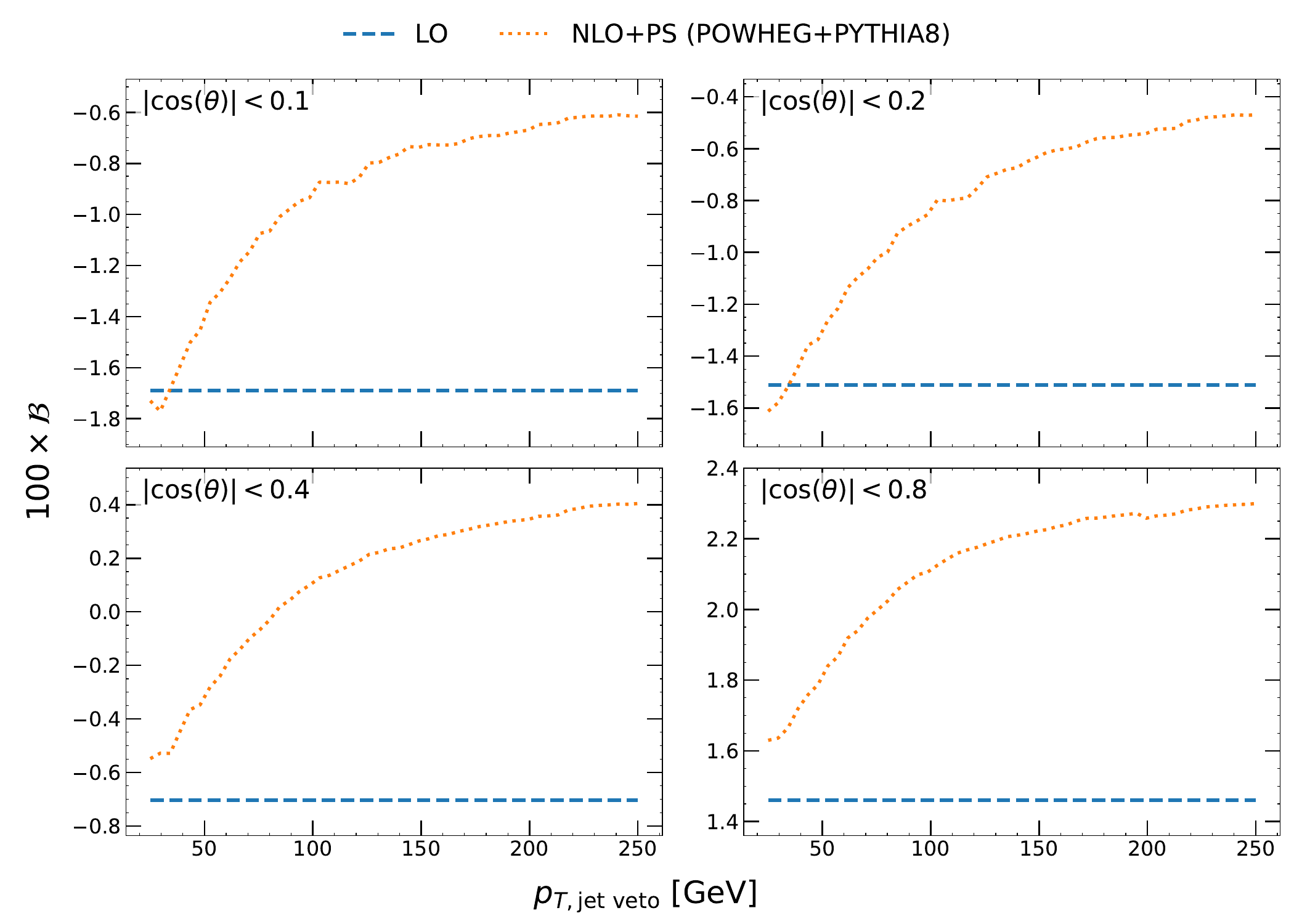}
\caption{The value of $100\times\mathcal{B}$ obtained for different cuts on the scattering angle of the $ZZ$ system in the $pp \rightarrow ZZ$ process ($\cos(\theta)$) and on the maximal allowable jet transverse momentum ($p_{T,\text{jet veto}}$). We observe that the NLO+PS prediction converges to the LO one as the jet veto becomes more aggressive.}
\label{fig:ZNLO}
\end{figure}

We consider four different $\cos(\theta)$ cuts at the level of $Z$-boson kinematics, presented in Figure~\ref{fig:ZNLO}. The results are plotted as a function of the jet veto $p_{T, \text{jet veto}}$; if any jet has a transverse momentum above this value, the event is rejected. We observe that the NLO+PS prediction for $\mathcal{B}$ converges to the leading-order prediction as the jet veto threshold decreases. The jet veto limits statistics, so its threshold and the $\cos(\theta)$ cut must be tuned jointly to maximise the statistical sensitivity. For the measurement, one should also condition the optimal eigenvectors $\boldsymbol{k}$ not just on the leading-order kinematics and helicity amplitudes, but also on the presence of a hard jet in the event and $ZZ+$jet helicity amplitudes. This will increase the significance of the violation of $\mathcal{B} \geq 0$. We expect this conclusion and qualitative behaviour to emerge for any quantum collider measurement with an optimised basis~\cite{FictitiousStates, WWFramesPittsburgh}.

\FloatBarrier

\section{Conclusion}
We showed that in a measurement noncontextual LHVT the response functions of spin-$J$ particles contain only spherical harmonics with $l\leq 2J$, provided the observed angular truncation holds for every preparation.

From existing measurements of $t\bar t$ spin entanglement, one may already exclude the $L_{\max}=1$ class. For spin-1 particles, we introduced a Bell-type inequality to rule out QDLMs. We computed higher-order corrections for $H\rightarrow ZZ^*$ decays and nonresonant $ZZ$ production at the LHC and proposed selection cuts to control them.

In principle, we can also exclude the entire class of LHVTs with analytic response functions. We cannot, however, rule out all LHVTs from decay distributions alone.

Finally, we showed that if the joint decay distribution contains no harmonics with $l>2J$ in either decay direction, we can truncate the response functions at $2J$ without changing this distribution. If we have ruled out all LHVTs with $L_{\max}\leq 2J$, at least one of the truncated response functions must then be negative for some decay direction.

\clearpage
\appendix
\section{Complex-valued response functions and singlet correlations}
\label{complexresponse}
Section~5 of Ref.~\cite{Dreiner2} considers the following complex-valued response function:
\begin{equation}
p(\hat{p}_a | \hat{\lambda}) = \frac1{\sqrt{2}}\left(1 + \mathrm{i} \sqrt{3c}\,\hat{p}_{a} \cdot\hat{\lambda}\right).
\label{eq:complex-response-example}
\end{equation}
where $c$ denotes the angular-correlation coefficient used in Ref.~\cite{Dreiner2}.
A related construction reproduces the quantum-mechanical prediction for a two-qubit singlet state, as measured by idealised polarimeters with external detector settings. For measurement outcomes $a,b = \pm 1$ and detector settings $\hat{x},\hat{y} \in S^2$, the joint distribution is given by (see Section~III.C.1 of Ref.~\cite{BIGPAPER})
\begin{equation}
p(a,b|\hat{x},\hat{y}) = \frac1{4} \left(1 - a b \,\hat{x} \cdot \hat{y}\right).
\label{eq:complex-singlet-distribution}
\end{equation}
Following Ref.~\cite{Dreiner2}, consider the response functions
\begin{align}
p(a | \hat{x},\hat{\lambda}) &= \frac1{2} \left(1 + \mathrm{i} \sqrt{3} a\, \hat{x}\cdot\hat{\lambda}\right), \\
p(b | \hat{y},\hat{\lambda}) &= \frac1{2} \left(1 + \mathrm{i} \sqrt{3} b\, \hat{y}\cdot\hat{\lambda}\right), \\
p(\hat{\lambda}) &= \frac{1}{4\pi}, \quad \hat{\lambda} \in S^2.
\label{eq:complex-local-factors}
\end{align}
Allowing these complex-valued response functions in place of real response functions gives the factorised average
\begin{align}
&\int\limits_{S^2} \mathrm{d}\Omega\, p(\hat{\lambda}) p(a | \hat{x},\hat{\lambda}) p(b | \hat{y},\hat{\lambda}) \nonumber \\
&\quad= \int\limits_{S^2} \mathrm{d}\Omega\,\left(\frac1{4\pi}\right) \, \frac1{2} \left(1 + \mathrm{i} \sqrt{3} a \,\hat{x}\cdot\hat{\lambda}\right)\, \frac1{2} \left(1 + \mathrm{i} \sqrt{3} b \,\hat{y}\cdot\hat{\lambda}\right) \nonumber \\
&\quad= \frac1{4}\left(1 - \frac{(\sqrt{3})^2}{3} a b \,\hat{x}\cdot \hat{y}\right)
= \frac1{4}\left(1 - a b \,\hat{x}\cdot \hat{y}\right)
\label{eq:complex-singlet-factorisation}
\end{align}
which reproduces the quantum mechanical distribution for arbitrary, $\lambda$-independent detector settings, seemingly contradicting Bell's theorem. The response functions, however, cannot be interpreted as conditional probabilities. Since the response functions of an LHVT must be real, nonnegative and normalised, this formal factorisation does not constitute a valid LHVT.

\section{Effect on the SS-Bell inequality bounds}
\label{app:SSBell}
\begingroup
\setlength{\abovedisplayskip}{4pt}
\setlength{\belowdisplayskip}{4pt}
\setlength{\abovedisplayshortskip}{3pt}
\setlength{\belowdisplayshortskip}{4pt}
Here, we show the impact of considering QDLMs as opposed to separable quantum mechanics on the SS-Bell expectation value, as reconstructed using quantum state tomography from $p(\boldsymbol{q}_A, \boldsymbol{q}_B)$. The correlation that generates the SS-Bell inequality is
\begin{equation}
\begin{split}
&\Tr\left(\rho\left[\hat{O}^{\mathrm{SS}}_{\boldsymbol{n}} \otimes \hat{O}^{\mathrm{SS}}_{\boldsymbol{m}}\right]\right) \\
&\quad= \Tr\left(\rho\left[\left(2(\boldsymbol{n} \cdot \hat{\vec{S}})^2 - \mathds{1}_3\right) \otimes \left(2(\boldsymbol{m} \cdot \hat{\vec{S}})^2 - \mathds{1}_3\right)\right]\right).
\end{split}
\end{equation}
The SS-Bell expectation value is defined as $\mathcal{I}^{\mathrm{SS}}_2 = \left|\Tr\left(\rho\,\hat{\mathcal{B}}^{\mathrm{SS}}\right)\right|$.

Quantum state tomography relates $\Tr\left(\rho\left[\hat{O}^{\mathrm{SS}}_{\boldsymbol{n}} \otimes \hat{O}^{\mathrm{SS}}_{\boldsymbol{m}}\right]\right)$ to moments of $p(\boldsymbol{q}_A, \boldsymbol{q}_B)$~\cite{SSBell}:
\begin{align}
\mathcal{C}^{\mathrm{SS}}_{\boldsymbol{n},\boldsymbol{m}}
&= \Tr\left(\rho\left[\hat{O}^{\mathrm{SS}}_{\boldsymbol{n}} \otimes \hat{O}^{\mathrm{SS}}_{\boldsymbol{m}}\right]\right) \nonumber \\
&= n_i n_j m_k m_l \left\langle
\left(4 Q^{A}_{ij} - \delta_{ij}\right)
\left(4 Q^{B}_{kl} - \delta_{kl}\right)
\right\rangle_{\boldsymbol{q}_A,\boldsymbol{q}_B}.
\end{align}
Plugging in the quadratic decomposition of $p(\boldsymbol{q}_A, \boldsymbol{q}_B)$ given by Equation~\eqref{eq:truncation2},
and integrating, we obtain
\begin{equation}
\mathcal{C}^{\mathrm{SS}}_{\boldsymbol{n},\boldsymbol{m}} = \sum\limits_{\lambda_A, \lambda_B \in \Lambda} p_H(\lambda_A, \lambda_B) \left(\boldsymbol{n}^T (4\,A(\lambda_A) - \mathds{1}_3)\boldsymbol{n}\right)\left(\boldsymbol{m}^T (4\,B(\lambda_B) - \mathds{1}_3)\boldsymbol{m}\right),
\end{equation}
where $A(\lambda_A)$ and $B(\lambda_B)$ must be positive semidefinite, symmetric, real $3{\times}3$ matrices of unit trace to correspond to a valid QDLM.

Separable quantum-mechanical models give the following bounds on $\Tr\left(\rho\left[\hat{O}^{\mathrm{SS}}_{\boldsymbol{n}} \otimes \hat{O}^{\mathrm{SS}}_{\boldsymbol{m}}\right]\right)$ and $\mathcal{I}^{\text{SS}}_2$:
\begin{align}
&-1 \leq \Tr\left(\rho\left[\hat{O}^{\mathrm{SS}}_{\boldsymbol{n}} \otimes \hat{O}^{\mathrm{SS}}_{\boldsymbol{m}}\right]\right) \leq 1 \quad \text{(separable QM)}, \\
&0 \leq \mathcal{I}^{\text{SS}}_2\leq 2 \quad \text{(separable QM)}.
\end{align}
QDLM bounds are obtained by observing that the eigenvalues of $A(\lambda_A)$ and $B(\lambda_B)$ cannot exceed 1
\begin{align}
&-3 \leq \mathcal{C}^{\mathrm{SS}}_{\boldsymbol{n},\boldsymbol{m}} \leq 9 \quad \text{(QDLMs)}, \\
&0 \leq \mathcal{I}^{\text{SS}}_2 \leq 18 \quad \text{(QDLMs)}.
\end{align}
Since the quantum-mechanical bound on
$\mathcal{I}^{\text{SS}}_2$ is $2\sqrt{2}$, the SS-Bell inequality cannot be used to reject QDLMs.
\endgroup

\section{Proof of Theorem~\ref{thm:bell}}
\label{app:proof}
\begin{proof}[Proof of Theorem \ref{thm:bell}\,(i)]
  Plugging in the general QDLM decomposition of $p(\boldsymbol{q}_A, \boldsymbol{q}_B)$ given by Equation~\eqref{eq:separability} into the definition of $\mathcal{B}$~\eqref{eq:tomography} and evaluating the angular integrals, we get
  \begin{align}
    \mathcal{B}
    = \min\limits_{K \in \mathbb{R}^{3\times3}}
    \sum\limits_{\lambda_A, \lambda_B \in \Lambda}
    \frac{\tr(K^T A(\lambda_A) K B(\lambda_B))}{\tr(K^T K)}
    p(\lambda_A, \lambda_B).
  \end{align}
  Since $A(\lambda_A)$ and $B(\lambda_B)$ are PSD, they admit Cholesky decompositions $A(\lambda_A) = L_{A,\lambda_A}^T L_{A,\lambda_A}$, $B(\lambda_{B}) = L_{B,\lambda_B}^T L_{B,\lambda_B}$. Substituting these in, we get
  \begin{align}
    \mathcal{B}
    &= \min\limits_{K \in \mathbb{R}^{3\times3}}
    \sum\limits_{\lambda_A, \lambda_B \in \Lambda}
    \frac{\tr(K^T L_{A,\lambda_A}^T L_{A,\lambda_A} K L_{B,\lambda_B}^T L_{B,\lambda_B})}{\tr(K^T K)}
    p(\lambda_A, \lambda_B) \nonumber \\
    &= \min\limits_{K \in \mathbb{R}^{3\times3}}
    \sum\limits_{\lambda_A, \lambda_B \in \Lambda}
    \frac{\tr\left((L_{A,\lambda_A} K L_{B,\lambda_B}^T)^T (L_{A,\lambda_A} K L_{B,\lambda_B}^T) \right)}{\tr(K^T K)}
    p(\lambda_A, \lambda_B)\geq 0.
  \end{align}
\end{proof}
\begin{proof}[Proof of Theorem \ref{thm:bell}\,(ii)]
  For a quantum system of two spin-1 particles described by a bipartite spin density matrix $\rho$, we have
  \begin{align}
    \tilde{C}_{3(i-1) + k, 3(j-1) + l}
    &= \frac1{16} \Tr\left(\rho\left[\{\hat{S}_i, \hat{S}_j\} \otimes \{\hat{S}_k, \hat{S}_l\}\right]\right), \\
    \Rightarrow \quad \mathcal{B}
    &= \min\limits_{K \in \mathbb{R}^{3\times 3}}
    \Tr\left(\rho\,\frac{K_{ik} K_{jl}\{\hat{S}_i, \hat{S}_j\} \otimes \{\hat{S}_k, \hat{S}_l\}}{16\tr\left(K^T K\right)}\right).
  \end{align}
  We seek the minimum value of $\mathcal{B}$ over all bipartite spin density matrices $\rho$. This corresponds to the minimal eigenvalue of the operator multiplying the density matrix inside of the trace, minimised over all $K$ matrices. We substitute the singular value decomposition $K = U \Sigma V^T$, where $\Sigma = \text{diag}(a, b, c)$ with $a, b, c \geq 0$, while $U$ and $V$ are orthogonal matrices. Notice that due to rotational properties of spin-1 matrices, $U$ and $V$ can be treated as rotations of the basis for particles $A$ and $B$, respectively, and thus can be, without loss of generality, absorbed into a redefinition of the density matrix $\rho$. Hence, we can take $K = \text{diag}(a, b, c)$. Adopting a basis for spin matrices in which $(\hat{S}_m)_{nl} = - \mathrm{i} \varepsilon_{mnl}$, we get
  \begin{equation}
  \label{eq:bigmatrixproof}
\begin{gathered}
\frac{K_{ik} K_{jl}\{\hat{S}_i, \hat{S}_j\} \otimes \{\hat{S}_k, \hat{S}_l\}}{16\tr\left(K^T K\right)}
= {} \\[-0.25em]
\frac{1}{8(a^2+b^2+c^2)}
\left(
    \renewcommand{\arraystretch}{1.2}
\begin{array}{ccc|ccc|ccc}
  2(b^2 + c^2) & \cdot & \cdot & \cdot & ab & \cdot & \cdot & \cdot & ac \\
  \cdot & 2c^2 & \cdot &  ab & \cdot & \cdot & \cdot & \cdot & \cdot\\
  \cdot & \cdot &  2b^2 & \cdot & \cdot & \cdot & ac & \cdot & \cdot  \\
  \hline
  \cdot &  ab & \cdot & 2c^2 & \cdot & \cdot & \cdot & \cdot & \cdot \\
   ab & \cdot & \cdot & \cdot & 2(a^2 + c^2) & \cdot & \cdot & \cdot & bc \\
  \cdot & \cdot & \cdot & \cdot & \cdot &  2a^2 & \cdot & bc & \cdot\\
  \hline
	  \cdot & \cdot & ac & \cdot & \cdot & \cdot &  2b^2 & \cdot & \cdot\\
	  \cdot & \cdot & \cdot & \cdot & \cdot & bc & \cdot & 2a^2 & \cdot\\
	  ac & \cdot & \cdot & \cdot & bc & \cdot & \cdot & \cdot &  2(a^2 + b^2)
\end{array}
\right)
\end{gathered}
  \end{equation}
  Since $a, b, c$ are all nonnegative, the only eigenvalues of this matrix that can become negative are
  \begin{align}
    \label{eq:eigenvalueset}
    \biggl\{
    \frac{2a^2 - bc}{8(a^2 + b^2 + c^2)},
    \frac{2b^2 - ac}{8(a^2 + b^2 + c^2)}, \frac{2c^2 - ab}{8(a^2 + b^2 + c^2)}
    \biggr\}.
  \end{align}
  Without loss of generality, let us pick the last eigenvalue for minimisation. It increases monotonically with $c$, so we set $c = 0$. Then we have
  \begin{align}
    \min\limits_{\text{QM}}\mathcal{B}
    = \lambda_{\min}
    = \min\limits_{a,b\geq0} -\frac{ab}{8(a^2 + b^2)} = \min\limits_{t\geq0} -\frac{t}{8(1 + t^2)}
    = -\frac{1}{16}.
  \end{align}
  This bound is reached when any two of $a, b, c$ are equal, and the other one is zero.
\end{proof}
States that reach the lower quantum bound are eigenvectors of the matrix in Equation~\eqref{eq:bigmatrixproof} corresponding to the eigenvalues in Equation~\eqref{eq:eigenvalueset}. Due to the freedom of local rotations introduced by the minimisation over $K$ matrices, the most general maximally violating state can be written as
\begin{equation}
\ket{\psi_{\min}} = \frac1{\sqrt{2}}\left(\ket{u_1 v_1} - \ket{u_2 v_2}\right),
\end{equation}
where $\ket{n}=n_x\ket{x}+n_y\ket{y}+n_z\ket{z}$
denotes a real Cartesian polarisation state in the basis
$(\hat S_i)_{jk}=-\mathrm{i}\varepsilon_{ijk}$, equivalently
the state with spin projection zero along the real unit
vector $\boldsymbol n$. The directions satisfy
$\boldsymbol u_1\cdot\boldsymbol u_2
=\boldsymbol v_1\cdot\boldsymbol v_2=0$.

\section{The quadrupole correlation matrix for \texorpdfstring{$H \rightarrow Z Z^*$}{H to ZZ*}}
\label{app:Higgs}
The $\tilde{C}$ matrix for the family of states described in Subsection~\ref{subsec:higgs-qdlm} is
\begin{equation}
\tilde C(\beta)=\frac{1}{8(2+\beta^2)}
\left(
    \renewcommand{\arraystretch}{1.2}
\begin{array}{ccc|ccc|ccc}
  2(1+\beta^2) & \cdot & \cdot & \cdot & 1 & \cdot & \cdot & \cdot & \beta \\
  \cdot & 2\beta^2 & \cdot &  1 & \cdot & \cdot & \cdot & \cdot & \cdot\\
  \cdot & \cdot &  2 & \cdot & \cdot & \cdot & \beta & \cdot & \cdot  \\
  \hline
  \cdot &  1 & \cdot & 2\beta^2 & \cdot & \cdot & \cdot & \cdot & \cdot \\
   1 & \cdot & \cdot & \cdot & 2(1+\beta^2) & \cdot & \cdot & \cdot & \beta \\
  \cdot & \cdot & \cdot & \cdot & \cdot &  2 & \cdot & \beta & \cdot\\
  \hline
	  \cdot & \cdot & \beta & \cdot & \cdot & \cdot &  2 & \cdot & \cdot\\
	  \cdot & \cdot & \cdot & \cdot & \cdot & \beta & \cdot & 2 & \cdot\\
	  \beta & \cdot & \cdot & \cdot & \beta & \cdot & \cdot & \cdot &  4
\end{array}
\right).
\end{equation}
We find that $\tilde{C}(\beta)$ is PSD only when $1/\sqrt{2} \leq |\beta| \leq 2$. This means that QDLMs can be rejected when $\beta$ is outside of this range. For values within this range the existence of a QDLM cannot be ruled out by our test.

\section{Analytic local hidden-variable models can be ruled out}
\label{sec:analytic}

We consider the broader class of LHVTs with analytic response functions (i.e.\ response functions which have a convergent power series expansion everywhere on the unit sphere) and demonstrate that suitable joint decay distributions can, in principle, exclude this entire class. However, such an exclusion is experimentally challenging, as the argument relies on the exact vanishing of the joint probability density.

An important property of analytic functions that we will use in the proof of this statement is a special case of the identity theorem: if an analytic response function $p(\boldsymbol{q} | \lambda)$, viewed as a function of $\boldsymbol{q}$ for any fixed $\lambda$, vanishes on a neighbourhood of any point in $S^2$, then it vanishes on all of $S^2$.\footnote{A neighbourhood of a point is a set containing all points within some non-zero distance of that point.}

Consider two spin-1/2 particles in the singlet state, both decaying with a spin-analysing power of 1. It is straightforward to show that the joint probability distribution of the decay products is
\begin{equation}
p(\boldsymbol{q}_A, \boldsymbol{q}_B) = \frac{1 - \boldsymbol{q}_A \cdot \boldsymbol{q}_B}{16 \pi^2}.
\label{eq:spinhalfdecaydistb.}
\end{equation}
Alternatively, one may consider two spin-1 particles in a singlet state decaying with a spin-analysing power of 1
\begin{equation}
p(\boldsymbol{q}_A, \boldsymbol{q}_B) = \frac{3(1 - \boldsymbol{q}_A \cdot \boldsymbol{q}_B)^2}{64 \pi^2}.
\end{equation}
Crucially, for correlations of this form, we have
\begin{equation}
\forall_{\boldsymbol{q} \in S^2} \quad p(\boldsymbol{q},\,\boldsymbol{q}) = 0.
\end{equation}
Plugging in the general LHVT decomposition from Equation~\eqref{eq:separability}, we get
\begin{equation}
\forall_{\boldsymbol{q} \in S^2} \sum\limits_{\lambda_A, \lambda_B \in \Lambda} p_A(\boldsymbol{q} | \lambda_A) \, p_B(\boldsymbol{q} | \lambda_B)\, p_H(\lambda_A, \lambda_B) = 0.
\end{equation}
Each term in the sum over $\lambda_A$ and $\lambda_B$ is nonnegative, so we conclude that
\begin{equation}
\forall_{\boldsymbol{q} \in S^2, \\ \lambda_A, \lambda_B \in \text{supp}(p_H(\lambda_A, \lambda_B))} \quad p_A(\boldsymbol{q} | \lambda_A) \, p_B(\boldsymbol{q} | \lambda_B) = 0,
\label{eq:implieszero}
\end{equation}
where $\text{supp}(\cdot)$ denotes the support of a probability distribution. Let us now assume that for some $ \lambda_A$, $p_A(\boldsymbol{q} | \lambda_A)$ is analytic in $\boldsymbol{q}$. For a valid LHVT, it cannot be identically zero, so by the special case of the identity theorem, it cannot vanish on any neighbourhood of a point on the sphere. Then Equation~\eqref{eq:implieszero} forces $p_B(\boldsymbol{q} | \lambda_B)$ to vanish on some neighbourhood. But $p_B(\boldsymbol{q} | \lambda_B)$ also cannot be identically zero. It follows that, to avoid contradiction, at least one of $p_A(\boldsymbol{q}_A | \lambda_A)$ or $p_B(\boldsymbol{q}_B | \lambda_B)$ must be nonanalytic. Therefore, no LHVT with analytic response functions for these correlations exists.

\section{Negativity of the shadow in surviving measurement contextual models}
\label{app:shadow}
Having discussed how bandwidth-limited LHVTs up to the $L_{\max}=2J$
boundary in Figure~\ref{fig:responsefunctions} can be excluded for spin-$1/2$ and spin-$1$ particles, we now investigate the structure of the measurement contextual LHVTs that remain beyond this boundary.

We define the \emph{shadow} $p^{\mathrm{sh}}(\boldsymbol q|\lambda)$ of a measurement contextual response function as its part containing only harmonics with $l\le2J$.
When the observed distribution contains no harmonics with $l>2J$, the
shadows reproduce it exactly, and they are real and normalised. They therefore satisfy every requirement on response functions with $L_{\max}=2J$ except nonnegativity, so excluding this class is precisely a statement about nonnegativity. For spin-1 particles, for instance, a violation of the inequality in Theorem~\ref{thm:bell} does not mean that the data cannot be reproduced with quadratic response functions, but
that these cannot all be nonnegative.

We show here that for every surviving model, some shadows are necessarily negative, so the higher-order components, although invisible in the data, are required for nonnegativity. We first illustrate this with Kasday's construction and then prove it in general.

Consider two spin-1/2 particles in the singlet state, with joint
distribution given by Equation~\eqref{eq:spinhalfdecaydistb.}. This
distribution contains only harmonics with $l\le1$ in each decay direction,
and since the state is entangled, all LHVTs with $L_{\max}=1$ are excluded
(Section~\ref{sec:bandwidth}). Kasday's construction, Equation~\eqref{eq:Kasday}, nevertheless reproduces it and is therefore an example of a surviving measurement contextual model. By orthonormality, the spherical-harmonic coefficients of
its response are $\int_{S^2}\dd\Omega\,Y_{lm}(\boldsymbol q)\,
\delta(\boldsymbol q-\lambda)=Y_{lm}(\lambda)$, so that
\begin{equation}
\delta(\boldsymbol q-\lambda)
=\sum_{l=0}^{\infty}\sum_{m=-l}^{l}
Y_{lm}(\lambda)\,Y_{lm}(\boldsymbol q).
\end{equation}
Harmonics of every order contribute, retaining only those with $l\le1$ gives the shadow
\begin{equation}
p^{\mathrm{sh}}(\boldsymbol q|\lambda)
=\frac{1+3\,\boldsymbol q\cdot\lambda}{4\pi}.
\label{eq:kasday_shadow}
\end{equation}
Replacing both responses in Kasday's model by
Equation~\eqref{eq:kasday_shadow} reproduces Equation~\eqref{eq:spinhalfdecaydistb.}
exactly. However, for $\boldsymbol q$ opposite to $\lambda$, the shadow equals $-1/(2\pi)$. In the notation of Equation~\eqref{eq:truncation1}, it corresponds to $\boldsymbol a=3\lambda$,
violating $|\boldsymbol a|\le1$. This holds for every $\lambda$, so the shadow itself is never a valid probability distribution. The higher-order harmonics, invisible
in the data, are precisely what keep $\delta(\boldsymbol q-\lambda)$
nonnegative.

To see that this is generic, suppose the observed joint distribution of two
spin-$J$ particles contains no harmonics with $l>2J$ in either decay
direction, and that all LHVTs with $L_{\max}=2J$ are excluded. By our previous theorem, any surviving LHVT must then be measurement contextual.

Splitting each response in Equation~\eqref{eq:separability} into its shadow and its
higher-order part, $p=p^{\mathrm{sh}}+p^{\mathrm{high}}$, gives four terms.
Every term containing $p^{\mathrm{high}}$ has harmonics with $l>2J$ in at
least one decay direction. Since the observed distribution contains no such
harmonics, these terms must cancel, leaving
\begin{equation}
p(\boldsymbol q_A,\boldsymbol q_B)
=\sum_{\lambda_A,\lambda_B\in\Lambda}
p_A^{\mathrm{sh}}(\boldsymbol q_A|\lambda_A)\,
p_B^{\mathrm{sh}}(\boldsymbol q_B|\lambda_B)\,
p_H(\lambda_A,\lambda_B).
\label{eq:shadow}
\end{equation}
The shadows are normalised, since they share the $l=0$ component of the
full response. If both were also nonnegative for almost every $\lambda$,
Equation~\eqref{eq:shadow} would define a valid LHVT with
$L_{\max}\le2J$, contradicting its assumed exclusion. Hence, for a set of
hidden variables of nonzero probability, at least one shadow must be
negative for some decay direction:
\begin{equation}
p_A^{\mathrm{sh}}(\boldsymbol{q}_A|\lambda_A)<0
\quad\text{or}\quad
p_B^{\mathrm{sh}}(\boldsymbol{q}_B|\lambda_B)<0.
\end{equation}

Hence, although shadows reproduce the observed joint distribution, they do not by themselves form a valid LHVT. The higher-order components of the responses are therefore necessary to maintain nonnegativity.

This result provides a concrete illustration of the connection between measurement contextuality and quasiprobability negativity as notions of nonclassicality established by Spekkens \cite{Spekkens2008}. Excluding measurement noncontextual LHVTs leaves only models whose response functions contain higher-order angular structure absent from the observed distribution. This structure is invisible but it is not idle: without it, the observed part of the response is not a valid probability distribution. The invisible part of a surviving model is thus essential to keeping the visible probabilities nonnegative.

\bibliographystyle{bibliostyle}
\bibliography{biblio}
\end{document}